\PassOptionsToPackage{table}{xcolor}

\documentclass{article} 
\usepackage{iclr2027_conference,times}

\usepackage{amsmath,amsfonts,bm}

\def\eqref#1{equation~\ref{#1}}

\def\1{\bm{1}}

\DeclareMathAlphabet{\mathsfit}{\encodingdefault}{\sfdefault}{m}{sl}
\SetMathAlphabet{\mathsfit}{bold}{\encodingdefault}{\sfdefault}{bx}{n}

\usepackage{wrapfig}
\usepackage{hyperref}
\usepackage{cleveref}
\usepackage{url}
\usepackage{booktabs} 
\usepackage{multirow}
\usepackage{makecell}
\definecolor{bestcolor}{RGB}{204, 236, 255}
\title{Scale-aware Identifiers for Generative Recommendation}

\author{
Peiyao Xiao$^{1}$\thanks{Work done during an internship at Amazon.},
Juan Zha$^{2}$,
Zheng Li$^{2}$,
Huiyuan Chen$^{2}$,
Chaosheng Dong$^{2}$,
Xiaoyu Lu$^{2}$,\\
\textbf{Kaiyi Ji$^{1}$,
Haiyang Zhang$^{2}$} \\
$^{1}$University at Buffalo \qquad $^{2}$Amazon \\
\texttt{\{peiyaoxi,kaiyiji\}@buffalo.edu} \\
\texttt{\{zhajuanv,amzzhe,huiyuach,chaosd,luxiaoyu,hhaiz\}@amazon.com}
}

\newcommand{\method}{SIGER}
\newcommand{\tok}{SRQ-VAE}
\newcommand{\uline}[1]{\underline{#1}}
\usepackage{graphicx}

\newcommand{\yellowcell}[1]{\cellcolor[HTML]{FFF2CC}#1}
\newcommand{\redcell}[1]{\cellcolor[HTML]{FADBD8}#1}
\newcommand{\greencell}[1]{\cellcolor[HTML]{E2F0D9}#1}
\newcommand{\best}[1]{\redcell{\textbf{#1}}}
\newcommand{\second}[1]{\yellowcell{\uline{#1}}}
\newcommand{\third}[1]{\greencell{#1}}
\usepackage{xcolor} 

\definecolor{bestred}{HTML}{C0392B}     
\definecolor{secondyellow}{HTML}{B7950B}  
\definecolor{thirdgreen}{HTML}{27AE60}   
\iclrfinalcopy 
\begin{document}

\maketitle

\begin{abstract}
Generative recommendation predicts the next item by autoregressively generating its semantic identifier (SID), making SID construction critical to recommendation performance. Existing hierarchical SID methods commonly use residual quantization (RQ), where each level selects a codeword and directly subtracts it from the residual. This update ignores the projection magnitude along the selected codeword and can produce non-orthogonal, non-minimum-norm residuals, leading to redundant decomposition across levels. Therefore, we propose Scale-aware Residual Quantization (SRQ), which computes projection magnitudes and subtracts the selected codeword with its corresponding scale, yielding an orthogonal, minimum-norm residual. To use the continuous magnitudes for autoregressive generation, we discretize them into quantile-based magnitude tokens. Together with codeword tokens, they form Scale-aware Identifiers for Generative Recommendation (\method{}).
Moreover, \method{} can be integrated into two-stage training, unified tokenizer--recommender training, and LLM-based post-training. Analysis shows that \method{} improves residual orthogonality and codebook utilization, reducing SID collision from $5.26\%$ to $2.99\%$ with codeword tokens alone and to $0.04\%$ with $128$ magnitude bins. These identifier-level improvements translate into stronger recommendation performance: \method{} improves two-stage baselines by up to $9.6\%$ Recall@5 and $9.9\%$ NDCG@5, improves over unified baselines by up to $2.4\%$ NDCG@5 on Beauty and $8.0\%$ Recall@10 on Pet, and achieves the best performance on Office in the LLM-based setting. Further ablations on 2-level and code-only variants show that \method{} encodes semantic information more compactly and demonstrate the effectiveness of scale-aware decomposition.
\end{abstract}

\section{Introduction}

Generative recommendation (GR) has recently emerged as a promising paradigm for modern recommender systems~\citep{P5, TIGER, liu2025generative, eagar, onerec-tech-v1, li2026unigrec, kong2025minionerec}. Unlike traditional recommenders that retrieve or rank items from a large candidate set using learned user--item matching scores~\citep{GRU4Rec, Caser, SASRec, sun2019bert4rec}, generative recommenders directly generate the target item in a tokenized output space. Specifically, each item is represented by a sequence of discrete semantic identifiers (SIDs) via a tokenizer, and the next item is predicted autoregressively by a recommender generating its SID conditioned on the user's interaction history. As such, recommendation is cast as a sequence-to-sequence generation task, replacing massive item-embedding tables with a compact, shared vocabulary~\citep{TIGER}.

Since generative recommenders encode interaction histories and prediction targets in the SID space, the quality of SID construction is central to their performance. Hierarchical SIDs are typically obtained by discretizing item embeddings with residual quantization (RQ) methods, including RQ-KMeans~\citep{luo2025qarm,liu2026rethinking} and RQ-VAE~\citep{TIGER}. RQ-KMeans is simple but often suffers from high identifier collision. Its variant, RK-Means, reduces the collision by uniformly assigning the same number of codewords in each cluster. However, this constraint can disrupt the natural semantic structure. Meanwhile, the most standard approach, RQ-VAE, learns codebooks with reconstruction objectives. Nevertheless, both methods update the residual by directly subtracting the selected codeword. This implicitly assumes that the residual contains exactly one unit of the selected direction, which generally does not hold. Specifically, given the residual $\bm v_l$ at level $l$ and the selected codeword $\bm e_l$, standard residual quantization updates the residual as $\bm v_{l+1}=\bm v_l-\bm e_l$. As a result, $\bm v_{l+1}$ is not necessarily orthogonal to $\bm e_l$ and does not attain the minimum residual norm~(\Cref{sec:prelim_limitation}). The next quantization level may therefore still need to encode information from the same semantic direction, leading to redundant decomposition across levels.


Motivated by this observation, we propose \emph{Scale-aware Residual Quantization} (SRQ), which records not only \textit{which} codeword but also \textit{how much} of the selected codeword direction is present. At each level, SRQ computes the projection magnitude for each codeword, selects the codeword that minimizes the scaled residual, and stores the selected codeword index together with its corresponding magnitude. This yields an orthogonal, minimum-norm residual and reduces redundant decomposition across levels. Since SRQ modifies only the residual update, it can be applied to different RQ-based tokenizers regardless of how their codebooks are constructed. However, while the projection magnitudes are continuous, predicting them through regression would also introduce a separate optimization target beyond standard token generation. We therefore discretize the magnitudes into level-wise quantile bins and represent them as additional magnitude tokens. Together with the codeword tokens, these form our \emph{Scale-aware Identifiers for Generative Recommendation} (\method{}), which preserve both semantic direction and magnitude while remaining fully compatible with autoregressive generation. As a tokenizer-level method, \method{} can be integrated into different GR paradigms, including two-stage training, unified tokenizer--recommender training~\citep{li2026unigrec}, and LLM-based post-training~\citep{kong2025minionerec}. Our contributions are summarized:
\begin{itemize}
    \item We identify a geometric limitation of residual-quantization-based SID construction. Standard RQ directly subtracts the selected codeword with a unit coefficient, which can leave a non-orthogonal and non-minimum-norm residual. 
    Across different Amazon Beauty, Toys, and Sports datasets, RQ-VAE leaves clear residual-codeword correlation, with average absolute cosine values around $0.15$--$0.26$ across quantization levels.

    \item We propose \method{}, a scale-aware SID framework instantiated by a scale-aware residual quantization (SRQ) tokenizer. It records both semantic direction and projection magnitude, improving codebook usage and identifier resolution. On Beauty, first-level codebook usage increases from $158/256$ to $256/256$ and entropy improves from $H=6.97$ to $H=7.73$; on Toys and Sports, first-level usage also improves from $117/256$ and $134/256$ to full usage. With $B=32$ magnitude bins, raw SID collision drops from $5.26\%$ to $0.21\%$ on Beauty, $9.62\%$ to $0.48\%$ on Toys, and $9.48\%$ to $0.69\%$ on Sports.

    \item We evaluate \method{} across three GR training paradigms: two-stage training, unified tokenizer-recommender training, and LLM-based SFT-then-RL post-training. \method{} improves two-stage performance by up to $9.6\%$ Recall@5 and $9.9\%$ NDCG@5, improves over UniGRec by up to $2.4\%$ NDCG@5 on Beauty and $8.0\%$ Recall@10 on Pet, and achieves all the best metrics on the Office in the LLM-based setting, with gains of $5.9\%$ HR@3, $4.2\%$ NDCG@3, and $2.4\%$ NDCG@10 over MiniOneRec.

    \item We provide detailed ablations showing that scale-aware identifiers capture more compact item information. A two-level \method{} variant maintains low collision rates of $\leq 3.28\%$ across datasets, while two-level RQ-VAE suffers from up to $53.47\%$ collision rates. Code-only \method{} variants, which use the same SID length as RQ-VAE, still improve over RQ-VAE, indicating that scaled residual decomposition improves the codeword itself. Adding magnitude tokens further increases identifier resolution and leads to stronger accuracy.

\end{itemize}


\section{Related Work}
\textbf{Sequential recommendation.}
Sequential recommendation aims to predict a user's next item of interest by modeling the chronological order and evolving dynamics of their historical interactions. Earlier studies model user behavior with Markov chains, recurrent neural networks, or convolutional networks~\citep{GRU4Rec, Caser}, while recent methods commonly adopt self-attention mechanisms or variant Transformer architectures to effectively capture complex, long-range dependencies across interaction sequences~\citep{SASRec, sun2019bert4rec,chen2022denoising,jin2024llm}. Typically, these approaches learn continuous, dense item embeddings and rank candidate items by measuring similarity against the learned user representation. Although effective in practice, they still follow the conventional discriminative recommendation paradigm, which requires scoring or retrieving items from a large candidate set at inference time. In contrast, generative recommendation directly predicts the target item by autoregressively generating its discrete semantic identifier conditioned on prior history.
\begin{figure}[t]
    \centering
    \includegraphics[width=\linewidth]{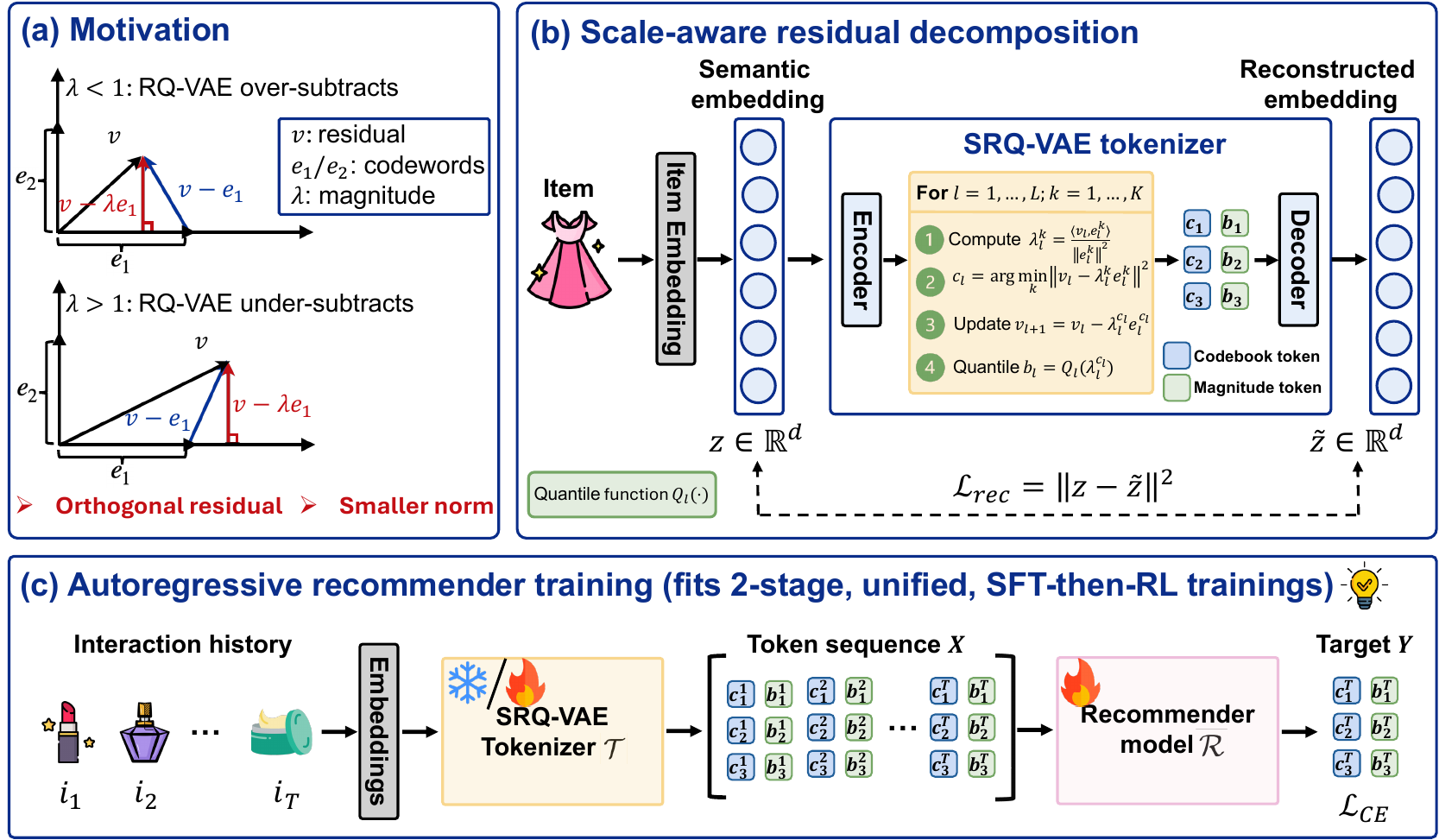}
    \caption{Overview of \method{}. (a) Standard residual quantization can leave a non-orthogonal, non-minimal residual. (b) The SRQ-VAE tokenizer constructs scale-aware identifiers by selecting codeword directions, quantizing projection magnitudes, and reconstructing item embeddings for training. (c) The tokenizer converts user histories into scale-aware SID sequences, and the generative recommender predicts the next target SID autoregressively.}\label{fig:pipeline}
\end{figure}



\textbf{Generative recommendation.}
Generative recommendation has recently emerged as a promising alternative to conventional retrieve-and-rank systems. P5~\citep{P5} and M6-Rec~\citep{cui2022m6} formulate multiple recommendation tasks as text generation with pretrained language models, but they usually rely on textual prompts or item IDs. TIGER~\citep{TIGER} introduces semantic identifiers generated by residual quantization and trains an autoregressive model to generate the next item's identifier. Following TIGER, several works improve generative recommendation from different perspectives. LETTER~\citep{wang2024learnable} enhances language-model-based recommendation with learnable token representations, while EAGER~\citep{wang2024eager} studies efficient and effective generative retrieval. RDRec~\citep{wang2024rdrec} explores knowledge distillation by transferring LLM-generated rationales into compact recommendation models. CARE~\citep{lin2026bringing} introduces cascaded reasoning to mitigate bias amplification during autoregressive generation. 

OneRec~\citep{OneRec} further introduces supervised fine-tuning and reinforcement-learning-based post-training. More recent methods focus on improving the alignment between tokenizer and recommender. ETEG-Rec~\citep{liu2025generative} explores end-to-end generative recommendation, and UniGRec~\citep{li2026unigrec} proposes soft identifiers to enable unified tokenizer--recommender optimization. MiniOneRec~\citep{kong2025minionerec} scales this paradigm with open-source LLM backbones and recommendation-oriented post-training. ReSID~\citep{liang2026rethinking} introduces recommendation-aware representation learning and quantization to improve information preservation and sequential predictability. These studies advance generative recommendation through different modeling and optimization strategies, while highlighting the importance of effective item representations and identifiers for downstream recommendation.


\section{Preliminary}
We formulate the next-item prediction as an autoregressive sequence generation task, which comprises two components: a tokenizer $\mathcal{T}$ and a recommender $\mathcal{R}$. Let $\mathcal{I}$ be the item set and $S=[i_1,\ldots,i_T]$ denote a user's interaction items with length $T$. It tokenizes all items via $\mathcal{T}$ and predicts the next item tokens via $\mathcal{R}$ conditioning on the tokenized history, rather than retrieving and then reranking from the full candidate set. 

\subsection{Residual-Quantization-based Item Tokenization}\label{sec:prelim_limitation}
The tokenizer $\mathcal{T}$ maps each item's semantic embedding $\bm{z}$, obtained from pretrained text encoders such as Sentence-T5 \citep{ni2022sentence} and BERT  \citep{devlin2019bert}, to a sequence of $L$ discrete tokens, referred to as the item's \emph{semantic identifier} (SID). A broad class of existing SID tokenizers constructs hierarchical identifiers using residual quantization (RQ). Let $\bm r$ denote the representation to be quantized, which can be either the original item embedding or a learned transformation of it. At each level $l\in[L]$, RQ maintains a codebook $\bm{\mathcal{C}}_l=\{\bm{e}_l^{k}\}_{k=1}^{K}$ with $K$ codewords. Starting from $\bm v_1=\bm r$, the nearest codeword is selected and directly subtracted from the current residual:
\begin{align}
    c_l
    =
    \arg\min_{k}
    \lVert\bm{v}_l-\bm{e}_l^{k}\rVert^2,
    \qquad
    \bm{v}_{l+1}
    =
    \bm{v}_l-\bm{e}_l^{c_l}.
    \label{eq:rq}
\end{align}
This produces the hierarchical identifier
$[c_1,\ldots,c_L]$ and the quantized representation
$\tilde{\bm r}=\sum_{l=1}^{L}\bm e_l^{c_l}$.

Different RQ-based tokenizers instantiate this procedure differently. RQ-VAE~\citep{TIGER} first maps the semantic embedding to $\bm r=\mathrm{Encoder}_{\mathcal T}(\bm z)$ and reconstructs $\tilde{\bm z}=\mathrm{Decoder}_{\mathcal T}(\tilde{\bm r})$. Its tokenizer is optimized with a reconstruction and quantization objective, $\mathcal{L}_{\mathrm{Token}}=\lVert\tilde{\bm z}-\bm z\rVert^2+\sum_{l=1}^{L}\Big(\lVert\mathrm{sg}(\bm v_l)-\bm e_l^{c_l}\rVert^2+\beta\lVert\bm v_l-\mathrm{sg}(\bm e_l^{c_l})\rVert^2\Big),$ where $\mathrm{sg}(\cdot)$ denotes stop-gradient and $\beta$ balances the encoder and codebook updates. RQ-KMeans \citep{luo2025qarm} constructs the codebooks through residual clustering instead, but uses the same residual update in~\cref{eq:rq}. Applying $\mathcal T$ to every item in $S$ flattens the interaction history into a token sequence $X=[c_1^{1},\ldots,c_L^{1},\ldots,c_1^{T},\ldots,c_L^{T}]$, while the target item $i_{T+1}$ is represented by $Y=[c_1^{T+1},\ldots,c_L^{T+1}]$.

\textbf{Limitation from a decomposition perspective.}
The residual quantization above is suboptimal as shown in \Cref{fig:pipeline}(a). At each level, RQ selects a codeword direction but subtracts it with a fixed unit coefficient. This implicitly assumes that the current residual $\bm{v}_l$ contains exactly one unit of the selected codeword $\bm{e}_l^{c_l}$, which generally does not hold. As a result, the updated residual may still contain a component along the selected direction. Specifically,
\begin{equation}
\langle\bm{v}_{l+1},\bm{e}_l^{c_l}\rangle
=
\langle\bm{v}_{l}-\bm{e}_l^{c_l},\bm{e}_l^{c_l}\rangle
=
\langle\bm{v}_l,\bm{e}_l^{c_l}\rangle-\lVert\bm{e}_l^{c_l}\rVert^2,
\end{equation}
which is generally nonzero unless the projection of $\bm{v}_l$ onto $\bm{e}_l^{c_l}$ has exactly unit coefficient. Therefore, information along the selected direction can remain in the residual and be re-encoded by later quantization levels. Moreover, it does not minimize the residual norm along the selected direction. For any nonzero codeword $\bm{e}$, consider approximating $\bm{v}$ by $\lambda\bm{e}$. The optimal coefficient solves $\lambda^{*}=\arg\min_{\lambda}\lVert\bm{v}-\lambda\bm{e}\rVert^2=\frac{\langle\bm{v},\bm{e}\rangle}{\lVert\bm{e}\rVert^2}$ and we have
\begin{align}
&\|\bm{v}-\bm{e}\|^2
-\|\bm{v}-\lambda^*\bm{e}\|^2= \bigl(\|\bm{v}\|^2-2\lambda^*\|\bm{e}\|^2
+\|\bm{e}\|^2\bigr)-\bigl(\|\bm{v}\|^2-(\lambda^*)^2\|\bm{e}\|^2\bigr)\nonumber\\
=&\|\bm{e}\|^2(1-\lambda^*)^2 \geq 0.
\end{align}
This shows that the standard update can leave a larger-than-necessary residual. Both issues arise because the tokenizer records only the selected codeword index while discarding the magnitude of $\bm{v}_l$ along that codeword direction. Such redundancy may also make tokenizer optimization less stable in practice. This motivates our scale-aware residual quantization (SRQ) in Section~\ref{sec:method_tok}.
\subsection{Autoregressive Recommender}
The recommender $\mathcal{R}$ generates the identifiers $Y$ of the target item autoregressively from the tokenized history $X$, and is instantiated as either a Transformer encoder--decoder or a decoder-only language
model. Existing generative recommenders differ in how $\mathcal{R}$ is trained, following one of three paradigms. \emph{Two-stage} training~\citep{TIGER}
learns the tokenizer and the recommender separately from scratch. \emph{Unified} training~\citep{kong2025minionerec} optimizes the
tokenizer and the recommender jointly under the recommendation objective.
\emph{SFT-then-RL} training~\citep{OneRec} finetunes $\mathcal{R}$ from a pretrained model, then sharpens its ranking ability via RL. 

Across these paradigms, the supervised objective is the cross-entropy of the target identifier, $\mathcal{L}_{\text{CE}}=-\sum_{l=1}^{L}\log P_{\theta}\!\left(Y_l\mid X, Y_{<l}\right)$. The RL stage refines $\mathcal{R}$ by maximizing an expected reward $r$ over generated identifiers, $ \max_{\theta}\;\mathbb{E}_{Y\sim\pi_{\theta}(\cdot\mid X)}\!\left[r(X,Y)\right],$ where $\pi_{\theta}$ is the recommender's generation policy parameterized by $\theta$. We study our method under all three paradigms.
\section{Method}\label{sec:method}
The limitation in Section~\ref{sec:prelim_limitation} stems from discarding the magnitude of the residual along each selected direction. We therefore make this magnitude explicit at every level, we retain not only \emph{which} codeword is selected but also \emph{how much} of it is present. We call the resulting method \method{} (\emph{Scale-aware Identifiers for GEnerative Recommendation}). \method{} computes and stores the per-level SIDs plus the magnitudes in the tokenizer $\mathcal{T}$ (Section~\ref{sec:method_tok}), trains the recommender $\mathcal{R}$ to predict the SIDs together with their quantized magnitudes (Section~\ref{sec:method_pred}), and is instantiated under all three training paradigms (Section~\ref{sec:method_paradigms}). The overview of the method is shown in \Cref{fig:pipeline}.
\subsection{Scale-aware Residual Quantization (SRQ)}
\label{sec:method_tok}
SRQ generalizes residual quantization by subtracting, at each level, the selected codeword scaled by its projection coefficient rather than at a unit coefficient. It measures how much of the residual lies along each codeword and retains the most dominant direction together with its magnitude. For the residual $\bm{v}_l$ (with $\bm{v}_1=\bm{r}$), the portion of $\bm{v}_l$ lying along a codeword $\bm{e}_l^{k}$ is the projection coefficient $\lambda_l^{k}=\langle\bm{v}_l,\bm{e}_l^{k}\rangle/\lVert\bm{e}_l^{k}\rVert^2$, whose scaled codeword $\lambda_l^{k}\bm{e}_l^{k}$ is the component of $\bm{v}_l$ along that direction. We select the codeword that accounts for the largest such component and subtract it:
\begin{equation}
c_l=\arg\min_{k\in[K]}\big\lVert\bm{v}_l-\lambda_l^{k}\bm{e}_l^{k}\big\rVert^2,
\qquad
\lambda_l=\lambda_l^{c_l},
\qquad
\bm{v}_{l+1}=\bm{v}_l-\lambda_l\,\bm{e}_l^{c_l}.
\label{eq:srq}
\end{equation}
The retained magnitude $\lambda_l$ minimizes the level-$l$ residual and leaves it orthogonal to the selected codeword, $\langle\bm{v}_{l+1},\bm{e}_l^{c_l}\rangle=\langle\bm{v}_l,\bm{e}_l^{c_l}\rangle-\lambda_l\lVert\bm{e}_l^{c_l}\rVert^2=0$, resolving both deficiencies of Section~\ref{sec:prelim_limitation}. Besides, equation~\ref{eq:srq} recovers RQ as the special case $\lambda_l\equiv1$.

When SRQ is applied to a VAE-based tokenizer, yielding \emph{SRQ-VAE}, each item is thereby decomposed into $L$ discrete directions $[c_1,\dots,c_L]$ and $L$ continuous magnitudes $[\lambda_1,\dots,\lambda_L]$, with quantized latent $\tilde{\bm{r}}=\sum_{l=1}^{L}\lambda_l\bm{e}_l^{c_l}$ and reconstruction $\tilde{\bm{z}}=\text{Decoder}_{\mathcal{T}}(\tilde{\bm{r}})$. \tok{} is trained with the RQ-VAE objective over the scaled codewords,
\begin{equation}
\mathcal{L}_{\text{Token}}=\lVert\bm{z}-\tilde{\bm{z}}\rVert^2+\sum_{l=1}^{L}\Big(\lVert\text{sg}(\bm{v}_l)-\lambda_l\bm{e}_l^{c_l}\rVert^2+\beta\lVert\bm{v}_l-\text{sg}(\lambda_l\bm{e}_l^{c_l})\rVert^2\Big),
\end{equation}
where $\text{sg}(\cdot)$ is the stop-gradient and a straight-through estimator passes gradients through the $\arg\min$ selection. Consequently, \tok{} stores each item $i\in\mathcal{I}$ as its identifier together with the corresponding magnitudes, i.e., the sequence of per-level pairs $[c_1,c_2\dots,c_L,\lambda_1,\lambda_2,...,\lambda_L]$.

\subsection{Generative Recommender}\label{sec:method_pred}
Under \method{}, the recommender predicts, for the target item $i_{T+1}$, both its codewords $[c_1,\dots,c_L]$ and its magnitudes $[\lambda_1,\dots,\lambda_L]$. The codewords are discrete and are generated autoregressively as in standard generative recommendation~\citep{TIGER}. The magnitudes, however, are continuous and do not fit this discrete generation as they cannot be emitted from the identifier vocabulary. Predicting them by regression is also unsuitable, as a squared-error objective is scale-sensitive and dominated by the levels of larger magnitude.

\textbf{Quantile binning.} To reconcile codewords and magnitudes, we discretize each magnitude $\lambda_l$ into $B$ bins with a quantile function $Q(\cdot)$. Cutting the level-$l$ magnitudes of the $N=|\mathcal{I}|$ catalogue items at their $1/B,2/B,\dots,(B-1)/B$ quantiles gives boundaries $\tau_{l,1}<\dots<\tau_{l,B-1}$, and an item's bin is the interval containing its magnitude,
\begin{equation}
b_l=Q_l(\lambda_l^{c_l})=\#\{\,k:\lambda_l^{c_l}\ge\tau_{l,k}\,\}\in\{0,\dots,B-1\}.
\end{equation}
Each bin stores the mean magnitude of its members, $\bar\lambda_{l,b}$, so that a bin decodes back to a scalar. By construction every bin holds about $N/B$ items, so the boundaries are denser where $\lambda_l$ is concentrated. Each item thus becomes a homogeneous sequence of $2L$ discrete tokens, 
\begin{equation}
\text{SIGER-ID}=(c_1,\dots,c_L,\,b_1,\dots,b_L)\in[K]^L\times[B]^L,
\end{equation}
where magnitude tokens naturally reduce item collision rate as a side-effect.

\textbf{Recommender training.} The SIGER-ID is homogeneous: codewords and magnitude bins are both discrete tokens, differing only in the vocabulary attached to each position. Writing it as $\bm{t}=(t_1,\dots,t_{2L})$, this vocabulary is
$\mathcal{V}_j=\{1,\dots,K\}\ \ \text{if}\ 1\le j\le L,
\mathcal{V}_j=\{0,\dots,B-1\}\ \ \text{if}\ L<j\le 2L,$
so $\mathcal{R}$ is a $K$-way classifier at the codeword positions and a $B$-way classifier at the magnitude positions. It predicts magnitudes through the same autoregressive mechanism as codewords and without architectural change. The history $X$ is flattened into these tokens, and $\mathcal{R}$ generates the target identifier: at step $j$ it forms a hidden state $\bm{d}_j$ from $X$ and $\bm{t}_{<j}$, and assigns
\begin{equation}
P(t_j=v\mid \bm{t}_{<j}, X)=\frac{\exp(\bm{w}_v^{\top}\bm{d}_j)}{\sum_{u\in\mathcal{V}_j}\exp(\bm{w}_u^{\top}\bm{d}_j)},\qquad v\in\mathcal{V}_j,
\end{equation}
where $\bm{w}_v$ is the output embedding of token $v$. No regression head or auxiliary magnitude loss is required: training minimizes a single cross-entropy over the $2L$ positions, $\mathcal{L}_{\text{CE}}=-\sum_{j=1}^{2L}\log P\big(t_j=t_j^{*}\mid \bm{t}_{<j}, X\big),$
with $\bm{t}^{*}$ the ground-truth identifier from the tokenizer. At inference, constrained beam search over valid identifiers retrieves the next item, matching both its codewords and its magnitudes.

\begin{figure}[t!]
    \centering
    \includegraphics[width=1\linewidth]{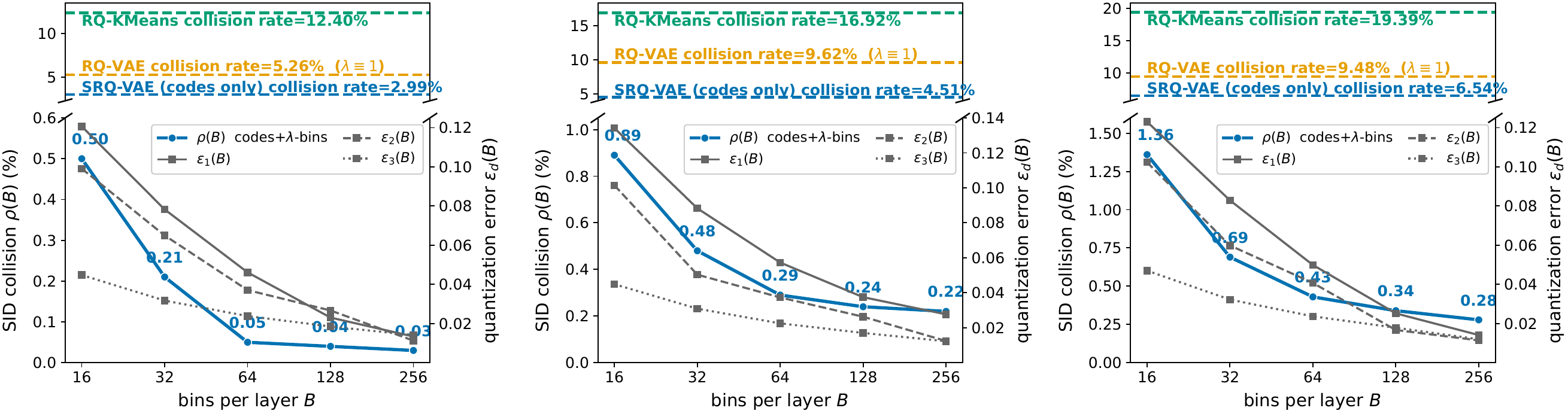}
    \caption{SID collision rate $\rho(B)$ and magnitude quantization error $\epsilon_d(B)$ under different magnitude-bin budgets on Beauty, Toys, and Sports, comparing RQ-KMeans, RQ-VAE, and code-only \tok{}. Magnitude-bin tokens further reduce $\rho(B)$ and $\epsilon_d(B)$.}
    \label{fig:collision}
    \vspace{-0.1in}
\end{figure}

\textbf{Trade-offs.} Quantile binning first introduces a \emph{representation} trade-off. Discretization sacrifices the precision of $\lambda_l$, and recovering it requires a larger bin count $B$, which monotonically reduces both the quantization error $\varepsilon_d(B)=(\mathbb{E}[(\lambda_l-\bar\lambda_{l,b_l})^2])^{1/2}$ and the identifier collision rate (\Cref{fig:collision}). The remaining two trade-offs stem from the identifier doubling to $2L$ tokens: the history $X$ and the generation target occupy extra positions, which incurs \emph{overhead}. Besides, $\mathcal{R}$ must emit $L$ additional tokens correctly, which raises the \emph{prediction difficulty}. The former is modest, since $L$ is short in practice ($L=3$); for the latter, we show that the standard backbone retains sufficient capacity to predict the magnitude tokens. We analyze all three effects in Section~\ref{sec:analysis}.

\subsection{Extension to Other Paradigms}\label{sec:method_paradigms}
\method{} can be plugged-and-played into both unified and LLM-based post-training paradigms.

\textbf{Unified training.}
In unified training, we relax the hard codeword selection into a differentiable assignment distribution. Different from the soft identifier formulation in \citep{li2026unigrec}, where the assignment probability is computed from the distance between the residual and each codeword, \method{} uses the distance to the corresponding scaled codeword. Specifically, for each level $l$, after computing the coefficient $\lambda_l^k$ for each codeword $\bm e_l^k$, we define the assignment probability, and relaxed scale-aware quantized residual with temperature $\tau$ as
\begin{equation}
p_l^k=\frac{\exp\left(-\|\bm v_l-\lambda_l^k\bm e_l^k\|^2/\tau\right)}{\sum_{j=1}^{K}\exp\left(-\|\bm v_l-\lambda_l^j\bm e_l^j\|^2/\tau\right)}; \qquad \bar{\bm q}_l=\sum_{k=1}^{K} p_l^k \lambda_l^k \bm e_l^k,
\qquad
\bm v_{l+1}=\bm v_l-\bar{\bm q}_l .
\end{equation}
This relaxation allows the codeword assignment to be optimized jointly with the recommender with suitable recommendation objectives. For the magnitude tokens, they are obtained after the scale coefficients are computed and assigned to quantile bins using the fixed bin boundaries. Therefore, we keep the magnitude-bin indices deterministic and do not apply a soft relaxation to them. 

\textbf{SFT-then-RL training.} The SFT-then-RL paradigm finetunes pre-trained models, and we replace the original SID tokenizer with our scale-aware tokenizer while keeping the LLM post-training procedure unchanged. In the SFT stage, the LLM is trained with the standard next-token prediction objective over the target \method{} identifier. 
In the RL stage, given a user prompt $x$, the policy generates a group of $G$ valid candidate identifiers $\{y^{(i)}\}_{i=1}^{G}$ with constrained decoding. Each candidate is mapped to an item and assigned a reward $R_i$, and the group-normalized advantage is $\hat{A}_i=\frac{R_i-\mu_{1:G}}{\sigma_{1:G}},$ where $\mu_{1:G}$ and $\sigma_{1:G}$ are the mean and standard deviation of rewards in the group. The model is optimized with the clipped GRPO objective  \citep{guo2025deepseek}:
$\mathcal{J}_{\mathrm{GRPO}}(\theta)=\mathbb{E}\left[\frac{1}{G}\sum_{i=1}^{G}\min\left(w_i\hat{A}_i,\mathrm{clip}(w_i,1-\epsilon,1+\epsilon)\hat{A}_i\right)-\beta\,\mathrm{KL}(\pi_{\theta}\|\pi_{\mathrm{ref}})\right],$
where $w_i=
\frac{\pi_{\theta}(y^{(i)}\mid x)}
{\pi_{\theta_{\mathrm{old}}}(y^{(i)}\mid x)}$. We use the same hybrid reward as MiniOneRec~\citep{kong2025minionerec}, combining a rule-based reward for generating the ground-truth item and a rank-aware reward that penalizes high-ranked negative candidates, which is (More details are provided in Appendix~\ref{app:reward}):
\begin{equation}
R(i_k,i_t)=R_{\mathrm{rule}}(i_k,i_t)+R_{\mathrm{rank}}(i_k,i_t),
\end{equation}
where $i_k$ and $i_t$ are the generated item and ground-truth, respectively. In the current method, we have not introduced additional rewards design for magnitude-bin tokens, and leave it for future work.


\section{Experiments}
\textbf{Evaluation protocols and datasets.}
We evaluate \method{} under three representative generative recommendation settings, using the corresponding public sequential recommendation benchmarks from prior work. 
Following GRID~\citep{ju2025generative}, we first conduct a modular SID-tokenizer comparison on three Amazon Review categories, Beauty, Toys, and Sports \citep{hou2026bridging}, where the downstream generative recommender is fixed and only the identifier construction method is changed. Following UniGRec~\citep{li2026unigrec}, we then evaluate \method{} in the unified tokenizer--recommender optimization setting with the same preprocessing and data splits. 
Following MiniOneRec~\citep{kong2025minionerec}, we further evaluate \method{} in the LLM-based generative recommendation pipeline on the Industrial and Office datasets from Amazon Reviews, with supervised fine-tuning and recommendation-oriented post-training. 
Across all settings, user interactions are ordered chronologically, and the task is next-item prediction from historical interaction sequences.

\textbf{Baselines.}
We compare \method{} with both traditional sequential recommenders and recent generative recommenders. 
Traditional baselines include Caser~\citep{Caser}, GRU4Rec~\citep{GRU4Rec}, SASRec~\citep{SASRec}, and BERT4Rec~\citep{sun2019bert4rec}. 
For generative recommendation, we compare with TIGER~\citep{TIGER}, LETTER~\citep{wang2024learnable}, EAGER~\citep{wang2024eager}, OneRec~\citep{OneRec}, DiscRec~\citep{liu2025discrec}, UniGRec~\citep{li2026unigrec}, and MiniOneRec~\citep{kong2025minionerec}. In the tokenizer-level comparison, we additionally compare different identifier construction methods, including RK-Means, R-VQ, and RQ-VAE~\citep{RQVAE}. All baselines are evaluated under their corresponding original protocols when available, and \method{} is inserted into the same pipeline by replacing the standard SID tokenizer with our scale-aware tokenizer.

\textbf{Models and metrics.}
For the two-stage experiments, we use Flan-T5-XL to extract item semantic embeddings and an encoder-decoder Transformer as the generative recommender, following the default GRID configuration with 4 encoder layers, 4 decoder layers, 6 attention heads, 128 hidden dimensions, and 1024 MLP dimensions~\citep{ju2025generative}.
For the unified experiments, we use the same backbone and training configuration as UniGRec~\citep{li2026unigrec}. For the SFT-RL experiments, we use Qwen2.5-1.5B-Instruct as the LLM backbone following MiniOneRec~\citep{kong2025minionerec}. We report Recall@3/5/10 and NDCG@3/5/10 and all trainings are conducted on a machine with 8 NVIDIA A100 GPUs.
\subsection{Codebook Analysis}\label{sec:analysis}

\textbf{Decomposition Quality and Coverage.}
\Cref{fig:cosinecoverage}(a) in the appendix directly verifies the geometric limitation discussed in Section~\ref{sec:prelim_limitation}. Across Beauty, Toys, and Sports, RQ-VAE leaves non-negligible correlation between the selected codeword and the next residual, with mean absolute cosine values around $0.15$--$0.26$ across layers and maximum values up to $0.89$. In contrast, \tok{} subtracts the projected component $\lambda_l\bm e_l^{c_l}$, making the residual orthogonal to the selected codeword for every item by construction. \Cref{fig:cosinecoverage}(b) further shows that \tok{} improves codebook coverage. At the first level, RQ-VAE uses only $158/256$, $117/256$, and $134/256$ codewords on Beauty, Toys, and Sports, respectively, while \tok{} uses all $256$ codewords at every level on all three datasets. Finally, \Cref{fig:collision} shows that better decomposition and magnitude tokens lead to lower identifier collision. With codeword tokens only, \tok{} reduces the collision rate: $5.26\%\rightarrow2.99\%$ on Beauty, $9.62\%\rightarrow4.51\%$ on Toys, and $9.48\%\rightarrow6.54\%$ on Sports. Adding magnitude-bin tokens further reduces the collision rate consistently: at $B=32$, the collision rates drop to $0.207\%$, $0.478\%$, and $0.686\%$ on Beauty, Toys, and Sports, respectively. The collision rate continues to decrease as $B$ increases, while the magnitude quantization error also becomes smaller, suggesting that scale-aware identifiers improve item resolution with a moderate bin budget.
\begin{table}[t!]
\centering
\caption{Performance of GR models with SIDs generated by different tokenization algorithms. The top-\textcolor{bestred}{1}/\textcolor{secondyellow}{2}/\textcolor{thirdgreen}{3} results are highlighted in red, yellow, and green, respectively.}
\resizebox{\textwidth}{!}{
\begin{tabular}{l|c|cccc|cccc|cccc}
\toprule
\multirow{2}{*}{Method} 
& \multirow[c]{2}{*}{\makecell[c]{Codebook\\level}} 
& \multicolumn{12}{c}{Recommendation Performance (Recall@5/Recall@10/NDCG@5/NDCG@10)} \\
\cline{3-14}
& & \multicolumn{4}{c|}{Beauty} 
  & \multicolumn{4}{c|}{Toys} 
  & \multicolumn{4}{c}{Sports} \\
\midrule
RK-Means &\multirow{5}{*}{3}
& 0.0422 & \third{0.0639} & 0.0277 & 0.0347 
& 0.0376 & \third{0.0577} & 0.0243 & \third{0.0308} 
& 0.0236 & \third{0.0353} & 0.0153 & \third{0.0191} \\

R-VQ &
& 0.0422 & 0.0638 & 0.0282 & 0.0351 
& 0.0327 & 0.0493 & 0.0209 & 0.0262 
& 0.0234 & 0.0352 & 0.0151 & 0.0189 \\

RQ-VAE &
& 0.0404 & 0.0593 & 0.0268 & 0.0329 
& 0.0342 & 0.0514 & 0.0224 & 0.0280 
& 0.0205 & 0.0312 & 0.0132 & 0.0166 \\

\textbf{SRQ-VAE} &
& \third{0.0426} & \second{0.0642} & \second{0.0295} & \second{0.0365} 
& \third{0.0383} & 0.0552 & \third{0.0252} & \third{0.0308} 
& \second{0.0240} & \second{0.0359} & \third{0.0155} & \second{0.0194}\\
\textbf{SRQ-VAE (code-only)} &
& \second{0.0433} & 0.0632 & \third{0.0291} & \third{0.0355} 
& \second{0.0390} & \second{0.0581} & \best{0.0265} & \best{0.0326} 
& \third{0.0237} & \third{0.0353} & \second{0.0160} & \best{0.0198}\\
\midrule
RQ-VAE & \multirow{3}{*}{2}
& 0.0365 & 0.0527 & 0.0252 & 0.0304 
& 0.0335 & 0.0489 & 0.0226 & 0.0276 
& 0.0218 & 0.0325 & 0.0142 & 0.0177 \\
\textbf{SRQ-VAE} &
& \best{0.0444} & \best{0.0647} & \best{0.0310} & \best{0.0369} 
& \best{0.0412} & \best{0.0600} & \second{0.0263} & \second{0.0323} 
& \best{0.0241} & \best{0.0363} & \best{0.0162} & \best{0.0198}\\

\textbf{SRQ-VAE (code-only)} &
& 0.0415 & 0.0593 & 0.0287 & 0.0344 
& 0.0365 & 0.0528 & 0.0250 & 0.0302 
& 0.0220 & 0.0341 & 0.0148 & 0.0187\\
\bottomrule
\end{tabular}}
\label{tab:rq_model_type}
\end{table}

\begin{wrapfigure}{r}{0.5\textwidth}
    \centering
    \includegraphics[width=0.5\textwidth]{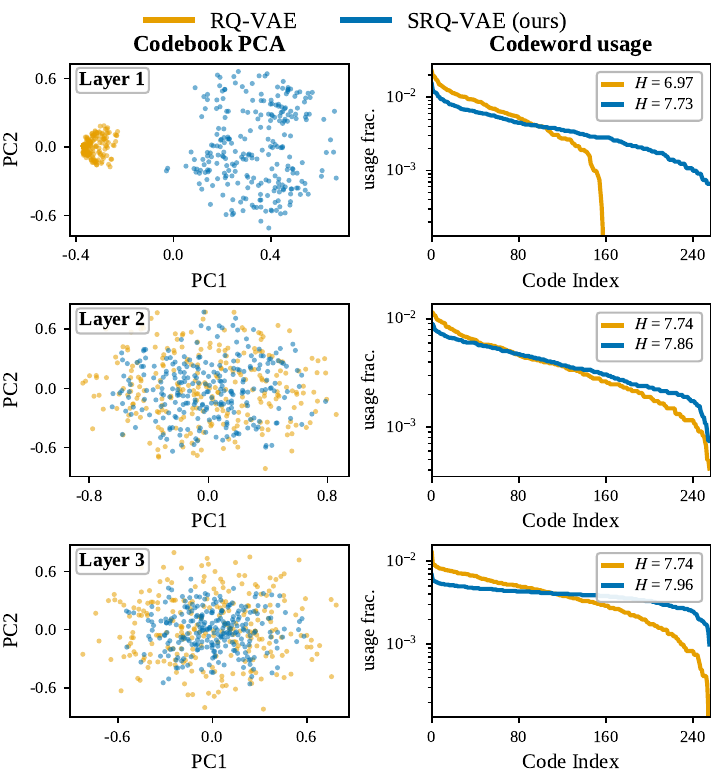}
    \caption{Codebook geometry and usage comparison between RQ-VAE and SRQ-VAE. Left: 2D PCA of $\ell_2$-normalized codewords. Right: sorted codeword usage in log scale, with entropy $H$. 
}
    \label{fig:codebook}
\end{wrapfigure}


\textbf{Geometry and usage. }Moreover, we inspect the geometry and usage of the learned codebooks in \Cref{fig:codebook}. The left-column projects the $\ell_2$-normalized codewords of each level residual into two dimensions with PCA, which highlights directional diversity. At the first level, RQ-VAE forms a compact cluster, indicating that many codewords represent similar directions, while \tok{} spreads more broadly across the projection space. The right-column usage curves show the same pattern quantitatively: RQ-VAE exhibits a sharp usage fraction cliff at rank $158$, leaving $98$ of $256$ codewords unused and reaching entropy $H=6.97$ bits, whereas \tok{} has a flatter usage distribution with entropy $H=7.73$ bits. This improved coverage helps explain why \tok{} already reduces identifier collisions with codeword tokens alone in \Cref{fig:collision}. At deeper levels, the two tokenizers show more similar geometry and usage, suggesting that the main utilization gap is concentrated at the first residual level.

\textbf{Magnitude distribution and binning.} \Cref{fig:lambda_distribution} in the appendix shows that $\lambda_l$ has non-uniform, level-dependent distributions: $\lambda_1$ is mostly positive, while $\lambda_2$ and $\lambda_3$ are more centered around zero. Quantile binning is therefore a natural choice, as it places more bin boundaries in dense regions of the distribution and provides finer resolution where most magnitudes occur.

\subsection{Main Results}


\textbf{Two-stage training.}
Table~\ref{tab:rq_model_type} compares different SID construction methods using Flan-T5-XL item embeddings and an 8-layer Transformer encoder--decoder recommender~\citep{ju2025generative}. 
Overall, SRQ variants consistently outperform the baseline tokenizers across Beauty, Toys, and Sports. Compared with the strongest RQ baseline, the best SRQ variant improves Recall@5 by $5.2\%$, $9.6\%$, and $2.1\%$ on Beauty, Toys, and Sports, respectively. 
For NDCG@5, the relative gains are $9.9\%$, $9.1\%$, and $5.9\%$, respectively. 
Similar gains are observed on Recall@10 and NDCG@10, showing that scale-aware identifiers provide stronger item representations.

\begin{table*}[t!]
\caption{The overall performance comparisons between the baselines and \textbf{SIGER-U}. The top-\textcolor{bestred}{1}/\textcolor{secondyellow}{2}/\textcolor{thirdgreen}{3} results are highlighted in red, yellow, and green, respectively.}
\label{tab:unified}
\centering
\resizebox{\textwidth}{!}{%
\renewcommand{\arraystretch}{1.1}
\begin{tabular}{lcccccccc}
\toprule
 & \multicolumn{4}{c}{Beauty} & \multicolumn{4}{c}{Pet} \\
\cmidrule(lr){2-5} \cmidrule(lr){6-9}
Method & Recall@5 & Recall@10 & NDCG@5 & NDCG@10 
       & Recall@5 & Recall@10 & NDCG@5 & NDCG@10 \\
\midrule

\multicolumn{9}{c}{\textbf{Traditional Methods}} \\
\midrule
Caser    & 0.0252 & 0.0415 & 0.0155 & 0.0208 & 0.0210 & 0.0369 & 0.0132 & 0.0183 \\
GRU4Rec  & 0.0397 & 0.0601 & 0.0270 & 0.0336 & 0.0300 & 0.0504 & 0.0188 & 0.0254 \\
SASRec   & 0.0403 & 0.0589 & 0.0271 & 0.0331 & 0.0237 & 0.0425 & 0.0142 & 0.0202 \\
BERT4Rec & 0.0322 & 0.0478 & 0.0219 & 0.0270 & 0.0199 & 0.0337 & 0.0124 & 0.0169 \\

\midrule
\multicolumn{9}{c}{\textbf{Generative Methods}} \\
\midrule
LETTER             & 0.0444 & 0.0699 & 0.0288 & 0.0370 & 0.0357 & 0.0590 & 0.0231 & 0.0306 \\
EAGER              & 0.0399 & 0.0536 & 0.0289 & 0.0333 & 0.0282 & 0.0404 & 0.0191 & 0.0230 \\
OneRec             & 0.0375 & 0.0567 & 0.0251 & 0.0312 & 0.0334 & 0.0539 & 0.0216 & 0.0282 \\
ETEG-Rec           & 0.0525 & 0.0809 & 0.0357 & 0.0448 
                   & {0.0450} & 0.0693 & 0.0292 & 0.0370 \\
DiscRec-T          & 0.0513 & 0.0765 & 0.0346 & 0.0427 & 0.0390 & 0.0624 & 0.0257 & 0.0333 \\
UniGRec            & \third{0.0548} & {0.0825} & \third{0.0368} & {0.0457} 
                   & \third{0.0470} & \third{0.0701} & \second{0.0315} & \third{0.0389} \\
                   \hline
\textbf{SIGER-U}            & \second{0.0555} & \third{0.0826} & \best{0.0377} & \best{0.0464} 
                   & \best{0.0484} & \best{0.0757} & \third{0.0312} & \second{0.0399} \\
\textbf{SIGER-U-2lvl}      & 0.0544  & \second{0.0828} & 0.0357 & \third{0.0463} & \second{0.0476} & \second{0.0738} & \best{0.0317} & \best{0.0401} \\
\textbf{SIGER-U (code-only)} & \best{0.0560} & \best{0.0834} & \second{0.0375} & \second{0.0463} 
                   & 0.0443 & \third{0.0716} & {0.0294} & {0.0381} \\
\bottomrule
\end{tabular}%
}
\end{table*}

\textit{Compact Codebooks.} A key advantage of SRQ is that it remains effective with fewer codebook levels. As shown in Table~\ref{tab:collision}, RQ-VAE with $2$-level codebooks has very high collision rates: $43.44\%$ on Beauty, $49.83\%$ on Toys, $53.47\%$ on Sports. This severe collision increase is reflected in Table~\ref{tab:rq_model_type}, where RQ-VAE-2lvl performs worse than 3-level RQ-VAE on most metrics. In contrast, 2-level SRQ-VAE keeps the collision rate much lower, with only $1.68\%$, $2.31\%$, and $3.28\%$ with $B{=}32$. It also outperforms 3-level SRQ-VAE on all metrics, suggesting that scale-aware magnitude tokens preserve item resolution while the shorter target sequence makes generation easier.

\textit{When Do Magnitude Tokens Help?} We further investigate the effect of magnitude tokens (MT) by varying their number while keeping the codebook levels fixed, as shown in Table~\ref{tab:magnitude_ablation}. The results reveal a trade-off between identifier resolution and autoregressive prediction difficulty. With 2-level codebooks, code-only SRQ-VAE has a high average collision rate of $34.22\%$, which decreases to $7.84\%$ with one magnitude token and $2.42\%$ with two magnitude tokens. Correspondingly, Recall@5 improves from $0.0415$ to $0.0444$ on Beauty and from $0.0365$ to $0.0412$ on Toys. In contrast, with 3-level codebooks, the initial collision rate is already relatively low at $4.68\%$. Although adding magnitude tokens further reduces collisions, it does not consistently improve recommendation performance. This is because SID matching requires all tokens to be correctly predicted, and additional magnitude tokens increase the difficulty of autoregressive generation. These results suggest that magnitude tokens are particularly beneficial for shallow codebook hierarchies with high collision rates, while code-only SIDs can be preferable when identifier resolution is already sufficient.

\begin{table}[t!]
\centering
\caption{Ablation study on the number of magnitude tokens. CT and MT denote codeword tokens and magnitude tokens, respectively. Average Collision denotes the mean SID collision rate (\%) across Beauty and Toys (lower is better). We vary the number of MTs while keeping the CT length fixed to investigate the trade-off between identifier resolution and recommendation performance.}
\resizebox{\textwidth}{!}{
\begin{tabular}{l|c|c|cccc|cccc}
\toprule
\multirow{2}{*}{Method} 
& \multirow[c]{2}{*}{\makecell[c]{Codebook\\level}} 
& \multirow[c]{2}{*}{\makecell[c]{Average\\Collision}} 
& \multicolumn{8}{c}{Recommendation Performance (Recall@5/Recall@10/NDCG@5/NDCG@10)} \\
\cline{4-11}
& & & \multicolumn{4}{c|}{Beauty} 
  & \multicolumn{4}{c}{Toys} \\
\midrule
RQ-VAE & 3 & 8.12
& 0.0404 & 0.0593 & 0.0268 & 0.0329 
& 0.0342 & 0.0514 & 0.0224 & 0.0280 \\
\midrule
SRQ-VAE (3CT) & \multirow{4}{*}{3} & 4.68
& \third{0.0433} & 0.0632 & {0.0291} & {0.0355} 
& {0.0390} & \third{0.0581} & \best{0.0265} & \best{0.0326} \\
SRQ-VAE (3CT+1MT) & & 1.82
& \second{0.0437} & \third{0.0641} & \third{0.0297} & \third{0.0361} & \second{0.0401} & \second{0.0585} & \third{0.0258} & \third{0.0322} 
 \\
SRQ-VAE (3CT+2MT) & & 0.84
& {0.0420} & {0.0638} & {0.0291} & {0.0359} 
& \third{0.0395} & {0.0554} & {0.0249} & {0.0307} 
 \\

SRQ-VAE (3CT+3MT) & & 0.46
& {0.0426} & \second{0.0642} & {0.0295} & \second{0.0365} 
& {0.0383} & 0.0552 & {0.0252} & {0.0308} \\
\midrule
SRQ-VAE (2CT) & \multirow{3}{*}{2} & 34.22
& 0.0415 & 0.0593 & 0.0287 & 0.0344 
& 0.0365 & 0.0528 & 0.0250 & 0.0302 \\
SRQ-VAE (2CT+1MT) & & 8.64
& {0.0429} & {0.0622} & \second{0.0299} & {0.0351} 
& {0.0371} & {0.0540} & {0.0251} & {0.0299} 
\\
SRQ-VAE (2CT+2MT) & & 2.42
& \best{0.0444} & \best{0.0647} & \best{0.0310} & \best{0.0369} 
& \best{0.0412} & \best{0.0600} & \second{0.0263} & \second{0.0323} \\

\bottomrule
\end{tabular}}
\label{tab:magnitude_ablation}
\end{table}

\textit{Efficiency and Ablations.} Table~\ref{tab:collision} further compares token length and training cost. Adding magnitude tokens increases the number of tokens per item from $3$ to $5$ in the 2-level setting and from $4$ to $7$ in the 3-level setting, with relative training time increasing to $1.17\times$ and $1.28\times$, respectively. To isolate the effect of scale-aware decomposition without extra magnitude tokens, we also evaluate code-only SRQ variants, which use the same number of tokens as RQ-VAE. In the 2-level setting, code-only SRQ-VAE improves over RQ-VAE-2lvl on all datasets. For example, Recall@5 increases from $0.0365$ to $0.0415$ on Beauty, from $0.0335$ to $0.0365$ on Toys, and from $0.0218$ to $0.0220$ on Sports. The 3-level code-only variant is stronger, achieving the best NDCG@5/10 on Toys and the best NDCG@10 on Sports. These results indicate that scaled residual decomposition improves the codeword hierarchy itself, while magnitude tokens provide higher accuracy.

\textbf{Unified training.}
We next evaluate \method{} under the unified tokenizer--recommender training setting. Table~\ref{tab:unified} reports the results on Beauty and Pet, where SIGER-U denotes \method{} integrated into the unified training pipeline. On Beauty, the best SIGER-U variant improves over UniGRec by $2.2\%$ in Recall@5, $1.1\%$ in Recall@10, $2.4\%$ in NDCG@5, and $1.5\%$ in NDCG@10. On Pet, the best SIGER-U variant improves over UniGRec by $3.0\%$ in Recall@5, $8.0\%$ in Recall@10, $0.6\%$ in NDCG@5, and $3.1\%$ in NDCG@10. The gains are moderate because the SASRec teacher mainly supervises codeword token prediction, without directly guiding the additional magnitude-bin tokens. Nevertheless, the consistent improvements suggest that scale-aware identifiers are compatible with unified training and can provide complementary gains beyond soft identifier optimization.

\textbf{LLM-based SFT-then-RL training.}
We further evaluate \method{} under the LLM-based SFT-then-RL setting in Table~\ref{tab:overall}. 
On Industrial, \method{} achieves the best Recall@5, Recall@10, and NDCG@10, while remaining competitive on the other metrics. 
On Office, \method{} achieves the best performance across all six metrics, improving over MiniOneRec by $5.9\%$, $4.2\%$, $1.3\%$, $2.0\%$, $2.5\%$, and $2.4\%$ on Recall@3, NDCG@3, Recall@5, NDCG@5, Recall@10, and NDCG@10, respectively. 
The gap between SIGER-SFT and SIGER with RL+SFT also shows that RL post-training is important for aligning generated identifiers with the final recommendation objective.

\textbf{Generalization to RQ methods.}
We also apply the scale-aware residual update to RQ-KMeans, yielding SRQ-KMeans. As shown in \Cref{tab:collision} and \Cref{tab:rq_kmeans_generalization} in the appendix, SRQ-KMeans achieves a much lower collision rate and competitive performance, suggesting that scale-aware decomposition can generalize to other residual-quantization tokenizers beyond VAE-based SIDs.

\section{Conclusion}
We propose \method{}, a scale-aware semantic identifier framework for generative recommendation. By recording both the selected codeword direction and its projection magnitude, \method{} improves residual decomposition and produces more informative item identifiers. Experiments across two-stage, unified, and LLM-based training settings show that \method{} improves identifier quality, reduces SID collisions, and consistently enhances recommendation performance. 

\section*{Acknowledgment}
The work of P. Xiao and K. Ji was partially supported by
NSF grants CCF-2311274, ECCS-2326592 and CAREER2442418.
\newpage
\section*{AI use statement}
In this work, we used generative AI tools only for language editing and revision of author-written text, including improving grammar, clarity, and presentation. We did not use generative AI tools for developing research ideas or designing the methodology. All AI-assisted language revisions were carefully reviewed by the authors to ensure that they preserved the intended technical meaning and did not introduce unsupported claims or inaccuracies. We take full responsibility for the final content of this work, including any text revised with the aid of generative AI.


\bibliography{iclr2027_conference}
\bibliographystyle{iclr2027_conference}
\newpage
\appendix
\section{Experimental details}
\subsection{Hyperparameter Choices}
We summarize the main hyperparameter choices used in our experiments. For two-stage training, item embeddings are extracted with a frozen Flan-T5-XL encoder with dimension $2048$. The SID tokenizer is trained from scratch using an MLP autoencoder with a $64$-dimensional latent space, codebook size $256$ per level, and either two or three codebook levels. For SRQ-VAE, we select the magnitude-bin size $B \in \{16,32,64,128\}$. The tokenizer is trained for $15{,}000$ steps with learning rate $10^{-3}$. The two-stage recommender is a TIGER-style encoder--decoder model trained from scratch with hidden size $128$, $4$ encoder layers, $4$ decoder layers, $6$ attention heads, dropout $0.15$, learning rate $10^{-3}$, and weight decay $10^{-4}$. We train it for $50{,}000$ steps and use constrained beam search over valid SID sequences for evaluation.

For unified tokenizer--recommender training, we first pretrain the SRQ-VAE tokenizer and then jointly optimize it with the recommender. The tokenizer uses Sentence-T5-base item embeddings, codebook size $256$ per level, latent dimension $32$; the main setting uses three codebook levels, while two-level variants are used for compactness analysis. The tokenizer is pretrained with Adam using learning rate $10^{-3}$ and batch size $1024$. The unified recommender uses a T5 encoder--decoder backbone with $6$ encoder layers, $6$ decoder layers, hidden size $128$, feed-forward dimension $512$, $4$ attention heads, and dropout $0.1$. For \method{}, the identifier contains three codeword tokens and three magnitude-bin tokens with $B=32$ quantile bins. During joint training, we use batch size $512$, T5 learning rate $5\times10^{-3}$, tokenizer learning rate $2\times10^{-8}$, and early stopping based on validation NDCG@10. Evaluation is performed with constrained beam search using beam size $30$.

\begin{figure}
    \centering
    \includegraphics[width=\linewidth]{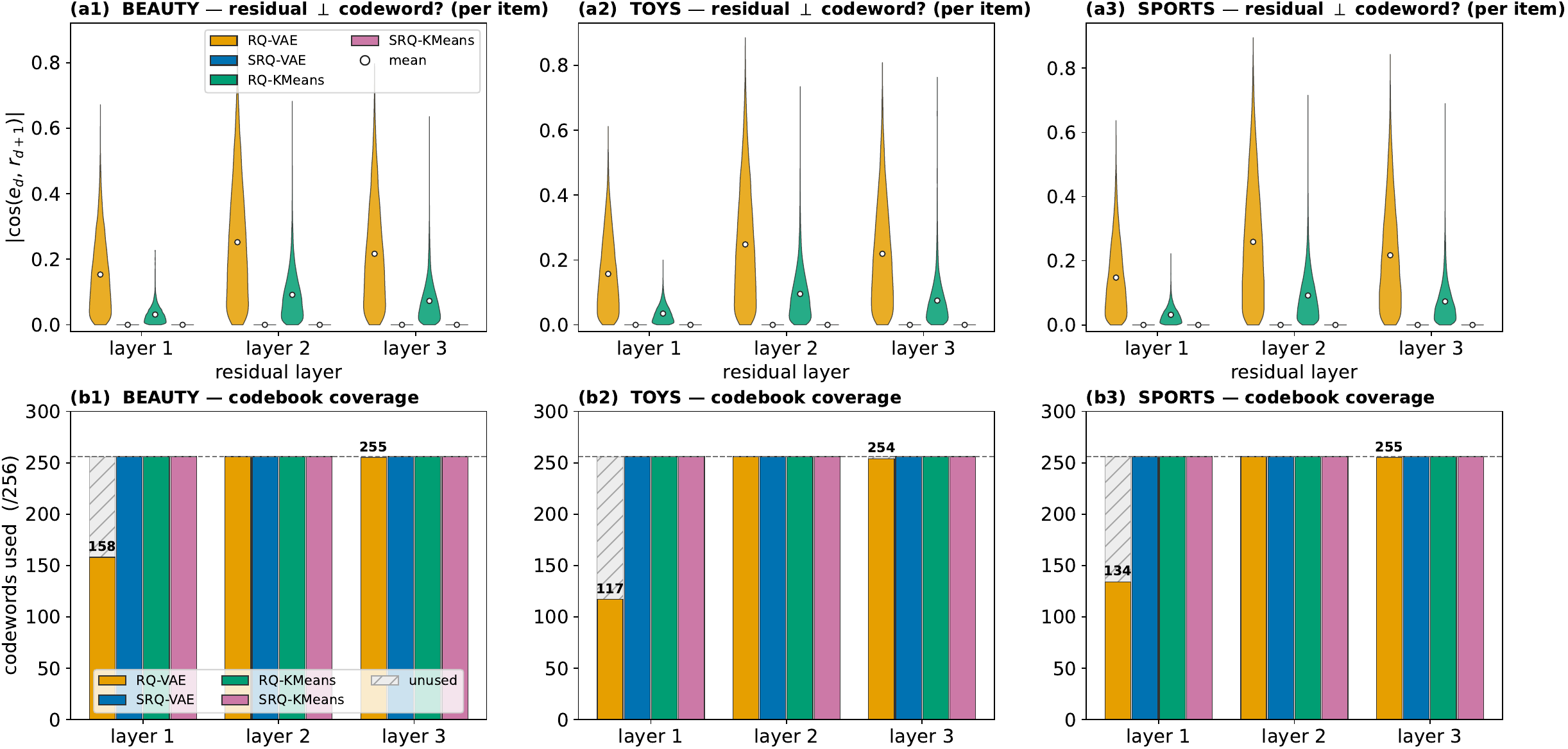}
    \caption{Codebook decomposition quality comparison among RQ-VAE, \tok{}, RQ-KMeans, and SRQ-KMeans. \textbf{(a)} \tok{} yields orthogonal residuals, while RQ-VAE and RQ-KMeans leave nonzero residual--codeword correlation. \textbf{(b)} \tok{} fully uses the codebook at every level, whereas RQ-VAE collapses, especially at level 1. }
    \label{fig:cosinecoverage}
\end{figure}

\subsection{Reward Formulation for SFT-then-RL Training}
\label{app:reward}

In the SFT-then-RL experiments, we use the same item-level hybrid reward as MiniOneRec~\citep{kong2025minionerec}. 
Given the ground-truth item $i_t$ and a generated candidate item $i_k$, the reward is defined as
\begin{equation}
R(i_k,i_t)
=
R_{\mathrm{rule}}(i_k,i_t)
+
R_{\mathrm{rank}}(i_k,i_t),
\end{equation}
where the rule-based reward measures whether the generated item matches the ground truth:
\begin{equation}
R_{\mathrm{rule}}(i_k,i_t)
=
\begin{cases}
1, & i_k=i_t,\\
0, & \mathrm{otherwise}.
\end{cases}
\end{equation}
The rank-aware component penalizes high-ranked negative candidates. 
Let $\rho_k$ denote the generation-probability rank of candidate item $i_k$, where $\rho_k=1$ is the highest-ranked candidate. 
We first compute
\begin{equation}
\tilde{R}_{\mathrm{rank}}(i_k,i_t)
=
\begin{cases}
0, & i_k=i_t,\\
-\frac{1}{\log(\rho_k+1)}, & \mathrm{otherwise},
\end{cases}
\end{equation}
and normalize it within the generated candidate group:
\begin{equation}
R_{\mathrm{rank}}(i_k,i_t)
=
-\frac{
\tilde{R}_{\mathrm{rank}}(i_k,i_t)
}{
\sum_{j=1}^{G}
\tilde{R}_{\mathrm{rank}}(i_j,i_t)
}.
\end{equation}
In our current implementation, we have not introduced additional rewards for magnitude-bin tokens.
\begin{table}[t!]
\centering
\caption{
Raw SID collision rate (\%, lower is better) on three Amazon datasets. 
Tokens/item includes the deduplication token. 
Training time is relative per-batch time normalized by 3-level RQ-VAE.
SRQ-VAE and SRQ-KMeans are with magnitude token uses $B{=}32$ quantile bins.
}
\label{tab:collision}
\begin{tabular}{lcccccc}
\toprule
\multirow{2}{*}{Tokenizer} & \multirow{2}{*}{Levels} & \multirow{2}{*}{Tokens/item} 
& \multicolumn{3}{c}{Collision Rate (\%)} 
& \multirow{2}{*}{Training time}\\
\cmidrule(lr){4-6}
& & & Beauty & Toys & Sports & \\
\midrule
RQ-VAE                 & \multirow{3}{*}{2} &\multirow{2}{*}{3} & 43.44 & 49.83 & 53.47 & \multirow{2}{*}{$0.86\times$} \\
SRQ-VAE (codes only)   &    &                & 28.41 & 32.61 & 41.64 \\
SRQ-VAE ($B{=}32$)     &    & 5              & \textbf{1.68} & \textbf{2.31} & \textbf{3.28} &$1.17\times$ \\
\midrule
RQ-KMeans & \multirow{5}{*}{3}& \multirow{4}{*}{4} & 12.40 & 16.92 & 19.39 &\multirow{4}{*}{$1.00\times$} \\
SRQ-KMeans ($B=32$) & &  & \textbf{0.12} & \textbf{0.39} & \textbf{0.45} & \\
RQ-VAE                 & & & 5.26 & 9.62 & 9.48 & \\
SRQ-VAE (codes only)   &      &              & \underline{2.99} & \underline{4.51} & \underline{6.54} \\
SRQ-VAE ($B{=}32$)     &      & 7             & \textbf{0.21} & \textbf{0.48} & \textbf{0.69} & $1.28\times$ \\
\bottomrule
\end{tabular}
\end{table}
\subsection{Additional results}
\textbf{Residual orthogonality and codebook coverage.}
Figure~\ref{fig:cosinecoverage} compares the decomposition quality and codebook usage of RQ-VAE, \tok{}, RQ-KMeans and its scale-aware variant, SRQ-KMeans. For residual orthogonality, RQ-VAE  leaves clear residual--codeword correlation, with average absolute cosine values of $0.153/0.252/0.217$ on Beauty, $0.157/0.248/0.219$ on Toys, and $0.148/0.259/0.217$ on Sports across levels $1$--$3$. In contrast, \tok{} reduces these values to nearly $0$ by construction, indicating that the selected codeword direction is effectively removed from the residual. Meanwhile, RQ-KMeans could not result in complete orthogonal residuals either. For codebook coverage, RQ-VAE uses only $158/256$, $117/256$, and $134/256$ first-level codewords on Beauty, Toys, and Sports, respectively, while \tok{} uses all $256/256$ codewords at every level. These results show that scale-aware decomposition improves both residual quality and codebook utilization.

\textbf{Collision rate and training cost.}
Table~\ref{tab:collision} shows that SRQ-VAE substantially reduces SID collisions with moderate overhead. In the two-level setting, RQ-VAE has high collision rates of $43.44\%$--$53.47\%$, while SRQ-VAE with $B{=}32$ reduces them to $1.68\%$--$3.28\%$. In the three-level setting, SRQ-VAE further lowers collisions to below $0.7\%$ on all datasets. Code-only SRQ-VAE also improves over RQ-VAE with the same token length, indicating that scaled residual decomposition improves the codeword hierarchy itself, while magnitude tokens provide additional identifier resolution at a moderate training-cost increase.

\begin{figure}[t!]
    \centering
    \includegraphics[width=\linewidth]{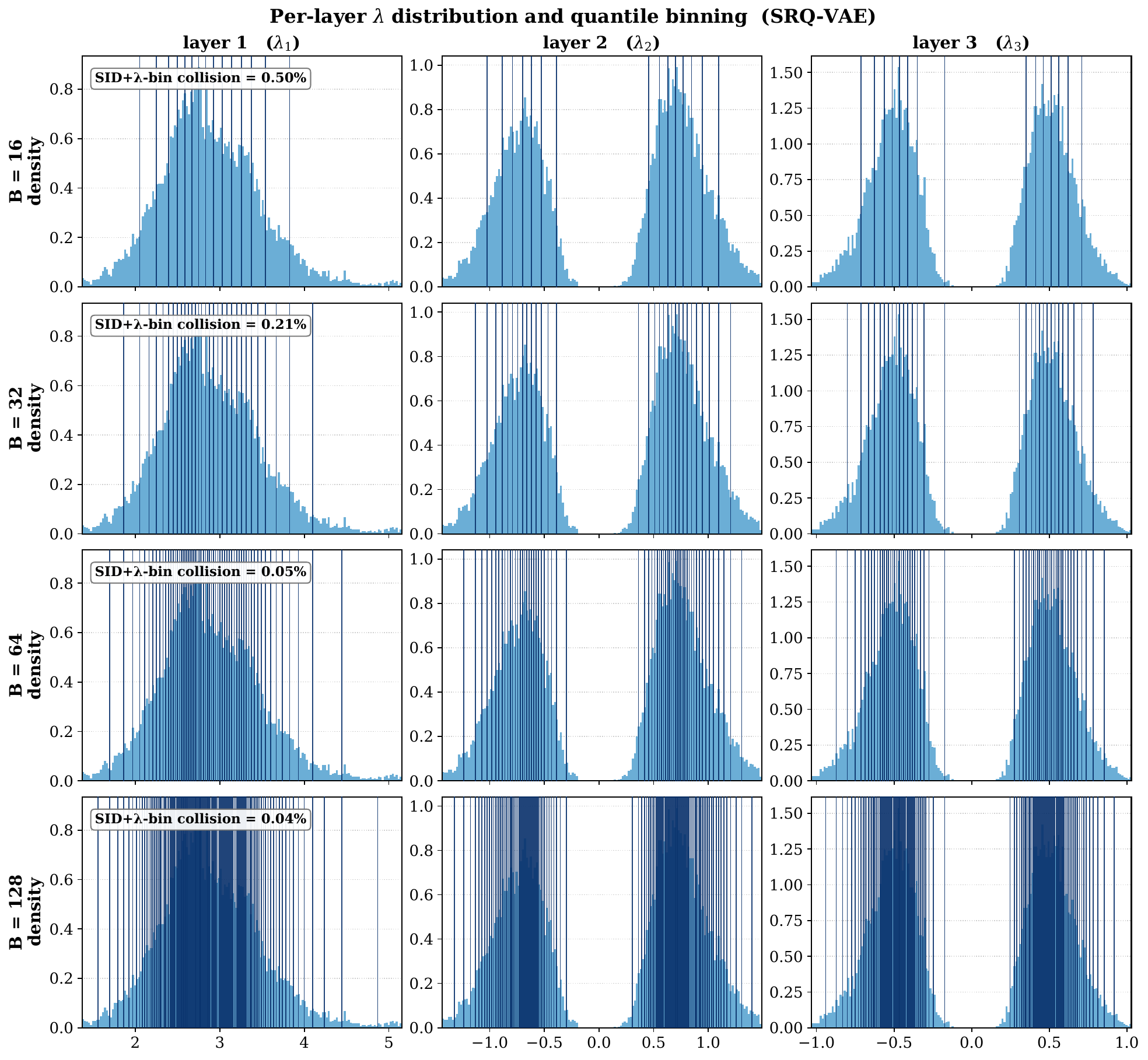}
    \caption{
Per-level $\lambda$ distributions and quantile binning on Beauty. Columns correspond to residual levels $l=1,2,3$, and rows use bin budgets $B\in\{16,32,64,128\}$. Blue vertical lines denote quantile bin boundaries. The first-level magnitudes are mostly positive, while deeper levels are more centered around zero. Quantile binning allocates finer resolution to dense regions of the $\lambda$ distribution and reduces identifier collisions as $B$ increases.
}
\label{fig:lambda_distribution}
\end{figure}

\textbf{Magnitude distribution and quantile binning.}
Figure~\ref{fig:lambda_distribution} visualizes the learned projection coefficients $\lambda$ on Beauty and the corresponding quantile bin boundaries. The distributions vary across residual levels: first-level coefficients are mostly positive, while deeper-level coefficients are more centered around zero. This suggests that different levels capture different residual patterns, making fixed-width binning less suitable. Quantile binning adapts to the empirical distribution at each level by allocating more bins to dense regions, which provides finer magnitude resolution and helps reduce SID collisions as the bin budget $B$ increases.
\begin{table}[ht]
\centering
\caption{
Generalization of scale-aware decomposition to different residual-quantization tokenizers. 
All methods use 3 codebook levels.
}
\resizebox{\textwidth}{!}{
\begin{tabular}{l|cccc|cccc|cccc}
\toprule
\multirow{2}{*}{Method}
& \multicolumn{12}{c}{Recommendation Performance (Recall@5/Recall@10/NDCG@5/NDCG@10)} \\
\cline{2-13}
& \multicolumn{4}{c|}{Beauty}
& \multicolumn{4}{c|}{Toys}
& \multicolumn{4}{c}{Sports} \\
\midrule
RQ-VAE
& 0.0404 & 0.0593 & 0.0268 & 0.0329
& 0.0342 & 0.0514 & 0.0224 & 0.0280
& 0.0205 & 0.0312 & 0.0132 & 0.0166 \\

\textbf{SRQ-VAE}
& \textbf{0.0426} & \textbf{0.0642} & \textbf{0.0295} & \textbf{0.0365}
& \textbf{0.0383} & \textbf{0.0552} & \textbf{0.0252} & \textbf{0.0308}
& \textbf{0.0240} & \textbf{0.0359} & \textbf{0.0155} & \textbf{0.0194} \\

\midrule
RQ-KMeans
& 0.0416 & 0.0635 & 0.0275 & 0.0346
& 0.0382 & 0.0572 & 0.0241 & 0.0302
& 0.0226 & 0.0346 & 0.0147 & 0.0186  \\

\textbf{SRQ-KMeans}
& \textbf{0.0430} & \textbf{0.0660} & \textbf{0.0293} & \textbf{0.0364}
& \textbf{0.0396} & \textbf{0.0589} & \textbf{0.0265} & \textbf{0.0327}
& \textbf{0.0233} & \textbf{0.0364} & \textbf{0.0155} & \textbf{0.0197} \\
\bottomrule
\end{tabular}}
\label{tab:rq_kmeans_generalization}
\end{table}

\textbf{Generalization to other residual-quantization tokenizers.}
To examine whether scale-aware decomposition is specific to RQ-VAE, we also apply the same projection-based update to RQ-KMeans, resulting in SRQ-KMeans. As shown in Table~\ref{tab:rq_kmeans_generalization}, SRQ-KMeans consistently improves over RQ-KMeans across all datasets and metrics. On Beauty, NDCG@5 increases from $0.0275$ to $0.0293$ and NDCG@10 from $0.0346$ to $0.0364$; on Toys, the improvements are more pronounced, with NDCG@5 increasing from $0.0241$ to $0.0265$ and NDCG@10 from $0.0302$ to $0.0327$. Similar gains are observed on Sports, where Recall@10 improves from $0.0346$ to $0.0364$ and NDCG@10 from $0.0186$ to $0.0197$. Overall, SRQ-KMeans improves all $12$ reported metrics over its RQ-KMeans counterpart, indicating that the benefit of scale-aware residual decomposition is not specific to RQ-VAE and can generalize to other residual-quantization tokenizers.



\begin{table}[t!]
\caption{
Performance comparison under the LLM-based SFT-then-RL setting. 
The top-\textcolor{bestred}{1}/\textcolor{secondyellow}{2}/\textcolor{thirdgreen}{3} results are highlighted in red, yellow, and green, respectively.
} 
\label{tab:overall}
\centering
\resizebox{0.9\textwidth}{!}{
\renewcommand{\arraystretch}{1.1}
\begin{tabular}{clllllll}
\hline
\multicolumn{1}{l}{Dataset} & Methods & Recall@3 & NDCG@3 & Recall@5 & NDCG@5 & Recall@10 & NDCG@10 \\ \hline

\multirow{14}{*}{\textbf{Industrial}} 
& \multicolumn{7}{c}{\textbf{Traditional}} \\ \cline{2-8} 
& GRU4Rec & 0.0638 & 0.0542 & 0.0774 & 0.0598 & 0.0999 & 0.0669 \\
& Caser   & 0.0618 & 0.0514 & 0.0717 & 0.0555 & 0.0942 & 0.0628 \\
& SASRec  & 0.0790 & 0.0700 & 0.0909 & 0.0748 & 0.1088 & 0.0806 \\ \cline{2-8} 

& \multicolumn{7}{c}{\textbf{Generative}} \\ \cline{2-8} 
& HSTU  & 0.0927 & 0.0885 & 0.1037 & 0.0918 & 0.1163 & 0.0958 \\
& TIGER & 0.0852 & 0.0742 & 0.1010 & 0.0807 & 0.1321 & 0.0908 \\
& LCRec & 0.0915 & 0.0805 & 0.1057 & 0.0862 & 0.1332 & 0.0952 \\ \cline{2-8} 

& \multicolumn{7}{c}{\textbf{LLM-based}} \\ \cline{2-8} 
& BIGRec & 0.0931 & 0.0841 & 0.1092 & 0.0907 & 0.1370 & 0.0997 \\
& D$^3$  & 0.1024 & \best{0.0991} & 0.1213 & 0.0989 & 0.1500 & \third{0.1082} \\
& S-DPO  & \third{0.1032} & 0.0906 & \third{0.1238} & \third{0.0991} & \second{0.1524} & \third{0.1082} \\ \cline{2-8} 

& \multicolumn{7}{c}{\textbf{Ours}} \\ \cline{2-8} 
& MiniOneRec 
& \best{0.1125} & \second{0.0988} & \second{0.1255} & \best{0.1042} & \third{0.1508} & \second{0.1123} \\
& \textbf{SIGER (SFT)} 
& 0.0933 & 0.0844 & 0.1092 & 0.0909 & 0.1432 & 0.1017 \\
& \textbf{SIGER (RL+SFT) }
& \second{0.1099} & \third{0.0974} & \best{0.1262} & \second{0.1041} & \best{0.1538} & \best{0.1131} \\

\hline

\multirow{14}{*}{\textbf{Office}} 
& \multicolumn{7}{c}{\textbf{Traditional}} \\ \cline{2-8} 
& GRU4Rec & 0.0629 & 0.0528 & 0.0789 & 0.0595 & 0.1019 & 0.0669 \\
& Caser   & 0.0748 & 0.0615 & 0.0865 & 0.0664 & 0.1093 & 0.0737 \\
& SASRec  & 0.0861 & 0.0769 & 0.0949 & 0.0805 & 0.1120 & 0.0858 \\ \cline{2-8} 

& \multicolumn{7}{c}{\textbf{Generative}} \\ \cline{2-8} 
& HSTU  & 0.1134 & 0.1031 & 0.1252 & 0.1079 & 0.1400 & 0.1126 \\
& TIGER & 0.0986 & 0.0852 & 0.1163 & 0.0960 & 0.1408 & 0.1002 \\
& LCRec & 0.0921 & 0.0807 & 0.1048 & 0.0859 & 0.1237 & 0.0920 \\ \cline{2-8} 

& \multicolumn{7}{c}{\textbf{LLM-based}} \\ \cline{2-8} 
& BIGRec & 0.1069 & 0.0961 & 0.1204 & 0.1017 & 0.1434 & 0.1091 \\
& D$^{3}$ & \third{0.1204} & \third{0.1055} & \third{0.1406} & \third{0.1139} & \second{0.1634} & 0.1213 \\
& S-DPO & 0.1169 & 0.1033 & 0.1356 & 0.1110 & 0.1587 & \second{0.1255} \\ \cline{2-8} 

& \multicolumn{7}{c}{\textbf{Ours}} \\ \cline{2-8} 
& MiniOneRec 
& \second{0.1217} & \second{0.1088} & \second{0.1420} & \second{0.1172} & \second{0.1634} & \third{0.1242} \\
& \textbf{SIGER (SFT)} 
& 0.1171 & 0.1033 & 0.1348 & 0.1106 & \third{0.1630} & 0.1196 \\
& \textbf{SIGER (RL+SFT) }
& \best{0.1289} & \best{0.1134} & \best{0.1439} & \best{0.1195} & \best{0.1675} & \best{0.1272} \\

\bottomrule
\end{tabular}
}
\end{table}

\end{document}